%% file: manuscript.tex
\documentclass[contemporary,large,namedate,webpdf]{oup-authoring-template}
\usepackage{iwc-review}
\usepackage{hyperref}
\graphicspath{{figures/}}
\input{sections/ms_frontmatter}
\input{config/authors}

\renewcommand\RLrunninghead{Whose Efficiency Counts?}
\hypersetup{pdftitle={\RLtitle}, pdfauthor={Rana Muhammad Ahmed; Yusra Sheikh; Farman Ali}, pdfsubject={}, pdfkeywords={}}

\begin{document}
\RLmaketitle
\pagestyle{headings}

\input{sections/ms_body}

\input{sections/ms_references}

\end{document}

%% file: sections/ms_frontmatter.tex
\newcommand\RLtitle{Whose Efficiency Counts? Human References and Time Criteria in Comparing Computer-Use Agents}
\newcommand\RLarticletype{Long research paper}
\newcommand\RLabstract{How efficient is an agent compared with people? The answer depends on which people, and on when the clock is read. We re-analysed fixed default-condition runs of Claude and Qwen on 47 tasks from a public accessibility benchmark, using successful-session durations from eight sighted and eight blind or low-vision participants as alternative references. Switching from the sighted to the blind and low-vision reference increased Claude's human-normalised margin by 67.6\% but reduced its scale-independent margin by 26.6\%: the increase in overall reference duration outweighed the opposing effect of task weighting. The conditional participant-resampling interval for this profile contrast included zero. The scale-independent margin integrates differences in weighted shares of recorded successful sessions ended by retrospective deadlines, emphasising earlier deadlines. On the primary task set, Qwen led early and Claude eventually led under every fixed positive task weighting. Post hoc, the observed references yielded three leader changes (sighted) and one (blind and low-vision), but disagreed on the leader for only 11.5 seconds. Under equal weights, the terminal winner's largest earlier shortfall was 10.6 percentage points. We propose a decision-first reporting workflow and reusable instrument for justifying reference choices and completion criteria and reporting the magnitude of criterion-dependent differences.}
\newcommand\RLkeywords{Human-centered computing $\rightarrow$ HCI design and evaluation methods; Human-centered computing $\rightarrow$ Empirical studies in accessibility; Computing methodologies $\rightarrow$ Intelligent agents; General and reference $\rightarrow$ Evaluation; General and reference $\rightarrow$ Measurement; General and reference $\rightarrow$ Metrics}

%% file: config/authors.tex
\newcommand\RLauthorA{Rana Muhammad Ahmed}
\newcommand\RLauthorB{Yusra Sheikh}
\newcommand\RLauthorC{Farman Ali}
\newcommand\RLauthorline{\RLauthorA\textsuperscript{1,$\ast$}, \RLauthorB\textsuperscript{1}, and \RLauthorC\textsuperscript{1}\par\vspace{7bp}{\fontsize{8.5bp}{11.5bp}\selectfont\color{black!75}\textsuperscript{1}Department of Computer Science, Bahria University, Islamabad, Pakistan\par\textit{\textsuperscript{$\ast$}Corresponding author: \href{mailto:ranamuhammadahmed6@gmail.com}{ranamuhammadahmed6@gmail.com}}\par}}

%% file: sections/ms_body.tex
\section{Introduction}\label{sec:1}

Picture two computer-use agents that have each attempted the same 47 computer tasks once. The recordings are finished, and nothing about them will change. In these archived runs, Claude succeeded on 38 tasks and Qwen on 12. An evaluator now asks a natural question: which agent is more efficient relative to people? Two groups attempted the same tasks: eight sighted participants and eight blind or low-vision participants. Between the two comparisons, only the human reference changes.

Under the blind and low-vision reference, Claude's normalised lead grows by two-thirds. Measured in a way that does not depend on the overall length of the reference, the same lead shrinks by a quarter. Both statements are true of the same agent runs. They pull apart because a reference has two properties. Its scale is how long the reference is overall: the blind and low-vision reference has a larger mean task duration, and uniformly rescaling the reference durations multiplies both human-normalised scores by the same factor without changing their task weights. Its profile is how that time is spread across tasks, which decides which agent differences the score emphasises. Here the scale grew by more than the profile took away, so the normalised lead rose even as the scale-independent lead fell.

Time poses a second puzzle. By the end of the runs, Claude had recorded many more successes, yet at a retrospective deadline of 60 seconds Qwen had the larger weighted share of recorded successful sessions already ended, under every fixed positive task weighting on the primary task set. The reciprocal-duration score, which rewards each success by the inverse of its recorded duration, does not settle which answer is right: its margin integrates the difference in recorded completion shares across all deadlines, giving more weight to earlier ones. The scalar alone does not reveal when either agent leads, and terminal success alone does not reveal how large an earlier deficit was. The race, in short, has more than one finish line.

The two puzzles translate into practical decisions for three groups. Agent evaluators must choose the completion criterion that matches the decision a comparison will inform; accessibility researchers must justify whose recorded durations supply the reference and what that choice implies; and benchmark maintainers must document clocks, outcome definitions and repeated runs so that later analyses can answer either question.

We investigate the sensitivity of comparative measurements derived from fixed agent executions, rather than estimating human--agent performance equivalence or accessibility benefit. Human reference durations are medians of valid recorded successful sessions under the original study conditions. Agent durations mark recorded session ends, not necessarily goal attainment. Differences in outcome assessment, stopping rules and infrastructure therefore constrain interpretation of the resulting measures, and the default-condition agents were not run under the cohorts' assistive conditions.

Within that scope we ask two analytical questions, formulated during analysis of released records rather than registered in advance. How does the construction of a group-based human reference affect the comparative margin between two fixed agents? And how does the completion criterion change their comparative ordering, and how much does any change matter? Our contribution is methodological: we bring established measurement and profile-based approaches together to identify how reference construction and completion criteria shape comparative conclusions on fixed executions (\hyperref[sec:2]{Section 2}). The paper makes three connected contributions:

\begin{enumerate}
\item \emph{Conceptual.} It separates the scale and the implicit task weighting (profile) of a group-based duration reference, and shows that the reciprocal-duration margin is a weighted integral of the difference between two completion profiles, which links the reference question to the deadline question (\hyperref[sec:3]{Section 3}).
\item \emph{Empirical--analytical.} On archived records it quantifies how reference choice and retrospective completion criteria alter the comparison of fixed executions (Studies I and II), and establishes the robustness and materiality of those changes under stated assumptions: conditional participant resampling, guarantees over hypothetical weight families on every count-compatible task support (at least three strict leader changes for every fixed positive weighting whose largest-to-smallest ratio is below two), and the size and duration of deadline-specific deficits.
\item \emph{Practical.} It translates the findings into a decision-first reporting workflow and a reusable instrument, with conditional guidance for each of these three groups (\hyperref[sec:7]{Section 7}; Supplement S9). The instrument synthesises the findings; it was applied to eight published evaluations but not validated with practitioners.
\end{enumerate}

\section{Human references, time criteria and agent evaluation}\label{sec:2}

\subsection{Human references}\label{sec:2.1}

Normalising an agent's cost by a human cost has a direct precedent. OSWorld-Human annotated a human trajectory for each OSWorld task and defined a weighted efficiency score 
\[
\mathrm{WES}^{+}=N^{-1}\sum_t r_t\,t^{\text{human}}_t/t^{\text{agent}}_t,
\]
 where $r_t$ marks success, $t$ counts steps and the sum runs over all $N$ tasks; the full score multiplies it by a penalty for the average number of steps spent on failed tasks (\refcite{abhyankar2026}{Abhyankar et al., 2026}, \S{}5.1). Embodied navigation uses an analogous ratio, capped at one, with the shortest path as its reference (\refcite{anderson2018}{Anderson et al., 2018}). We change two things: we measure elapsed time rather than steps, and we take the reference from a group of people whose durations vary rather than from a single trajectory. The resulting time-based analogue of $\mathrm{WES}^{+}$ is the object we examine, not the full published score.

Reference dependence of averaged normalised ratios is a longstanding concern in systems benchmarking, where the geometric mean was recommended over the arithmetic mean of normalised results (\refcite{fleming1986}{Fleming \& Wallace, 1986}). With positive task values, the ratio of two agents' geometric means of normalised values does not depend on the reference. Both agents here have recorded failures with zero credit, however, so both geometric means would be zero and their ratio undefined (0/0); dropping failures or changing their credit would redefine the estimand, so we examine the success-weighted arithmetic score as specified.

Once people supply the reference, it matters who they are. Replacing a beginner human baseline with human world records changed claims of superhuman Atari performance (\refcite{toromanoff2019}{Toromanoff et al., 2019}). The time-horizon method of \refcite{kwa2025}{Kwa et al. (2025)} expresses capability as the duration that skilled human baseliners take on tasks an agent completes with a given probability. \refcite{wei2025}{Wei et al. (2025)} reviewed 115 human baselines in model evaluations and called for more rigour and transparency in how they are built and reported. Their reporting checklist covers how a baseline is collected, including the population of interest, sampling, quality control, interface and scoring equivalence and uncertainty; it does not explicitly request reporting of how a chosen baseline's scale and task weighting, or the completion criterion, shape an agent comparison. \refcite{wallach2025}{Wallach et al. (2025)} treat such evaluation as measurement, in which a background concept must be systematised before it is operationalised. ``Efficiency relative to people'' is exactly such a concept: the population, the attempts that count and the summary of their durations are all part of its operationalisation.

\subsection{Time criteria and profiles}\label{sec:2.2}

Other evaluation traditions make the time criterion explicit. Performance profiles report the cumulative distribution of performance ratios across problems (\refcite{dolan2002}{Dolan \& Moré, 2002}), and data profiles report the fraction of problems solved within each computational budget (\refcite{more2009}{Moré \& Wild, 2009}). Optimisation benchmarking platforms take runtime to reach a target as the central performance measure and display whole runtime distributions (\refcite{hansen2021}{Hansen et al., 2021}). Because performance profiles take each solver's ratio to the best solver on each problem, the apparent ranking of solvers that are not the best can change when a solver is added or removed (\refcite{gould2016}{Gould \& Scott, 2016}). In reinforcement learning, where a few runs leave aggregate results uncertain, performance profiles of score distributions and interval estimates have been proposed for reporting (\refcite{agarwal2021}{Agarwal et al., 2021}). The completion profile in \hyperref[sec:3]{Section 3} is a weighted data profile of absolute recorded times with a fixed support and weights, so a third agent would not change the pairwise comparison. Survival analysis compares curves by their area up to a specified horizon, the restricted mean survival time (\refcite{royston2013}{Royston \& Parmar, 2013}); our finite-horizon integrals share only the idea of integration over a restricted horizon, not the unweighted area or survival inference.

Usability research has long treated time as one aspect of quality in use rather than as its summary. ISO 9241-11:2018 situates usability within a specified context of use and defines efficiency in relation to the resources used and the results achieved (\refcite{international2018}{International Organization for Standardization, 2018}, \S{}3.1.13); its 1998 edition related resources to the accuracy and completeness of goal achievement, as quoted by \refcite{hornbaek2006}{Hornb{\ae}k (2006, p. 82)}. In his review of 180 studies, objective task completion time was measured by 57\% of them and was usually treated as a resource that successful interfaces minimise, although a handful of studies read longer times as motivation or engagement (\refcite{hornbaek2006}{Hornb{\ae}k, 2006, p. 87}). \refcite{hornbaek2006}{Hornb{\ae}k (2006, p. 97)} recommends keeping accuracy and completeness out of the calculation of efficiency and reporting efficiency per task or goal, and a meta-analysis of raw data from 73 studies found that effectiveness and efficiency measures correlate at only .247 (\refcite{hornbaek2007}{Hornb{\ae}k \& Law, 2007}). A reciprocal-duration score that gives failures zero credit folds effectiveness and efficiency into one number: it combines binary outcome credit with one recorded resource, elapsed time, and is a particular operational measure rather than a complete measure of efficiency in the standard's sense. Sections 5 and 6 show what that folding hides when the time reference comes from people. Work in this journal has argued that evaluating intelligent systems must go beyond technical performance and usability metrics to their impact on users' work (\refcite{scholtz2006a}{Scholtz, 2006}), and \refcite{scholtz2006b}{Scholtz et al. (2006)} measured how much such systems contributed to analysts' tasks and at what cost in workload and process deviations. Our question is narrower: how a human reference enters an agent's performance measure, not whether agents benefit users.

\subsection{Conclusions that survive many weightings}\label{sec:2.3}

Decision analysis has long asked which conclusions survive every admissible weighting, rather than one chosen weighting. Stochastic multiobjective acceptability analysis explores the weight space (\refcite{lahdelma1998}{Lahdelma et al., 1998}), and robust ordinal regression identifies conclusions that hold for all compatible value functions (\refcite{greco2008}{Greco et al., 2008}). We borrow that logic for a bounded family of task weights: instead of choosing weights, we report the leaders that every weighting in a family must produce.

\subsection{The accessibility benchmark and the gap}\label{sec:2.4}

A11y-CUA recorded eight sighted and eight blind or low-vision participants on 60 tasks in desktop and web applications, and found that agents performed worse under assistive-technology conditions than in their default condition (\refcite{gubbi2026b}{Gubbi Mohanbabu, Natalie, Kim, et al., 2026}). The same team's comparison framework, MAP, compares human and agent traces by sequence, pattern and effort similarity; its effort similarity compares action counts and times label by label through symmetric log-ratios (\refcite{gubbi2026a}{Gubbi Mohanbabu, Natalie, Guo, \& Pavel, 2026}, \S{}4.3). We instead use group-based duration references inside a success-weighted comparative score. A contemporary field study took a complementary route: in a three-week diary study, blind screen-reader users issued their own commands to agents, whose attempts were coded for success, partial completion and step progress, and interviews explored users' needs (\refcite{kodandaram2026}{Kodandaram et al., 2026}). Standardised speed benchmarks for computer-use agents report wall-clock times including failures and show human results as reference lines (\refcite{aggarwal2026}{Aggarwal et al., 2026}).

Accessibility research shows why recorded durations need context. Blind screen-reader users who kept time diaries reported losing time to interaction barriers such as confusing page layouts and unlabelled forms (\refcite{lazar2007}{Lazar et al., 2007}), and ability-based design asks systems, not users, to adapt to users' abilities and contexts (\refcite{wobbrock2011}{Wobbrock et al., 2011}). Both perspectives support reading a reference duration as a product of the technology and study conditions in which it arose, not as a direct measure of ability, task importance or accessibility need; neither identifies the causes of the cohort differences analysed here.

Existing work therefore establishes reference-sensitive normalisation, profile-based evaluation and the need for rigorous human baselines (Wei et al., 2025; Wallach et al., 2025). We examine their joint interpretive consequences in group-based human-duration comparisons of fixed computer-use agent executions: separating the scale and task weighting of a reference, linking the score to retrospective completion profiles, quantifying the materiality of criterion-dependent differences and translating those distinctions into reporting practice.

\section{A common measurement framework}\label{sec:3}

We take a fixed, finite set of $N$ tasks and two agents, C and Q (Claude and Qwen in our data). For agent $a$ on task $t$, $Y_{at}$ is 1 for a recorded success and 0 for a known failure; runs with unknown outcomes are excluded. In the reciprocal-duration analysis, every included recorded success has a finite, strictly positive duration $C_{at}$, in minutes: the elapsed time between the recorded start and end of the session. This marks the end of the recorded session, which need not be the first instant at which the task goal was achieved. The task-level reciprocal-duration contribution is

\[
x_{at}=\begin{cases}1/C_{at} & \text{recorded success},\\ 0 & \begin{tabular}[t]{@{}l@{}}known failure, whether or not\\ a duration was recorded.\end{tabular}\end{cases}
\]

This score mixes speed and success: it is not capped at one, and it gives a known failure zero credit without deducting the time the failed run used.

\subsection{Two properties of a human reference}\label{sec:3.1}

In words, a human reference has a size and a shape. Its size, the \textbf{scale}, is how long people took per task on average. Its shape, the \textbf{profile}, is how their time is distributed across tasks, and it acts as a set of task weights: tasks on which people took longer count for more. Formally, for human cohort $g$ let $H_{gt}>0$ be the median duration of the cohort's valid successful sessions on task $t$. The scale is $m_g=N^{-1}\sum_tH_{gt}$, the mean reference duration per task in minutes, and the profile is $p_{gt}=H_{gt}/\sum_sH_{gs}$, positive task weights summing to one. The profile weights derive from human durations; they are not task importance, preference, burden, accessibility need or ability. The time-based analogue of $\mathrm{WES}^{+}$ factorises into the two:

\begin{equation*}
E_{ag}=\frac1N\sum_tH_{gt}\,x_{at}=m_g\,Q_{ag},\qquad Q_{ag}=\sum_tp_{gt}\,x_{at}.
\tag{1}\label{eq:1}
\end{equation*}

$E$ is dimensionless. $Q$, in inverse minutes, is a reference-weighted mean of task-level reciprocal contributions; it is neither an operational rate nor throughput, which divides total successes by total recorded time. Multiplying every $H_{gt}$ by a common constant multiplies $E$ by that constant and leaves $Q$ unchanged.

To compare the agents, write $d_t=x_{\mathrm{C}t}-x_{\mathrm{Q}t}$ for the signed task-level difference. The \textbf{scale-independent margin} is $M_g=\sum_tp_{gt}d_t$, in inverse minutes, and the \textbf{normalised margin} is $L_g=m_gM_g$, dimensionless. ``Scale-independent'' means only that $M_g$ is unchanged when every human duration is multiplied by the same positive constant; it still depends on the agents' clock. For a sighted reference $S$ and a blind and low-vision reference $B$,

\begin{equation*}
\begin{gathered}
\Delta\equiv M_B-M_S=\operatorname{Cov}_{p_S}\!\Big(\frac{p_B}{p_S},\,d\Big),\\
\frac{L_B}{L_S}=\frac{m_B}{m_S}\cdot\frac{M_B}{M_S}\quad(M_S\neq0).
\end{gathered}
\tag{2}\label{eq:2}
\end{equation*}

A change of reference therefore multiplies the normalised margin by a scale factor and a profile factor. The covariance identity has the form of the selection term in \refcite{price1970}{Price (1970)}: because $p_B/p_S$ has mean one under $p_S$, $\Delta$ is negative exactly when the tasks the new profile up-weights tend to carry smaller signed differences. When $M_S>0$, as here, a negative $\Delta$ makes the profile factor $M_B/M_S=1+\Delta/M_S$ smaller than one; the general sign cases are in Supplement S2.4.

An invented two-task example shows the mechanism exactly. Claude succeeds on task 1 in 1 minute and on task 2 in 2 minutes; Qwen fails task 1 and succeeds on task 2 in 1 minute, so $d=(+1,-0.5)$ min\textsuperscript{\textminus1}. Reference S has medians 1.5 and 0.5 minutes ($m_S=1$, $p_S=(0.75,0.25)$); reference B has 3.9 and 2.1 minutes ($m_B=3$, $p_B=(0.65,0.35)$). Then $M_S=0.625$ and $M_B=0.475$ min\textsuperscript{\textminus1}, while $L_S=0.625$ and $L_B=1.425$: the normalised margin more than doubles although the scale-independent margin shrinks, because B is three times as long and also shifts weight towards the task on which Qwen was faster. These invented values are not cohort estimates.

\subsection{The time criterion inside the score}\label{sec:3.2}

The second question is what the reciprocal-duration score assumes about time. A recorded success that ended at $C$ counts at every deadline $b\ge C$, and $\int_C^\infty b^{-2}\,db=1/C$. For positive normalised weights $p$, define the \textbf{completion profile} as the weighted share of tasks whose recorded successful sessions had ended by deadline $b$:

\begin{equation*}
F_{a,p}(b)=\sum_{t:\,Y_{at}=1}p_t\,\mathbf 1(C_{at}\le b).
\tag{3}\label{eq:3}
\end{equation*}

Summing the reciprocal identity over successes gives

\begin{equation*}
\begin{gathered}
Q_{a,p}=\int_0^\infty F_{a,p}(b)\,\frac{db}{b^{2}},\\
M_p=\int_0^\infty D_p(b)\,\frac{db}{b^{2}},\\
D_p=F_{\mathrm{C},p}-F_{\mathrm{Q},p}.
\end{gathered}
\tag{4}\label{eq:4}
\end{equation*}

The scale-independent margin is therefore an inverse-square-weighted integral of the difference between the two completion profiles. $F$ and $D$ are weighted shares, reported in per cent and percentage points. Choosing the reciprocal-duration score fixes the kernel $b^{-2}$; it is not an extra parameter, a probability distribution over deadlines or a model of anyone's patience. $D_p$ is a right-continuous step function whose sign at $b$ says which agent leads by that deadline. A single-deadline comparison reads one point of $D_p$, whereas the score integrates the whole curve. The same score is also the $\tau^{-2}$-weighted area under an equal-weight data profile whose per-task cost unit is the reference duration $H_{gt}$ (Supplement S2.9). Equation (4) therefore re-expresses established profile machinery; what it adds is a time axis in absolute minutes on which task weights and reference scale come apart.

\subsection{Integration to a finite horizon}\label{sec:3.3}

An evaluator may care only about deadlines up to some horizon $T$. Beyond the latest recorded success, $D_p$ is constant at the weighted success margin $S_p=\sum_tp_t(Y_{\mathrm{C}t}-Y_{\mathrm{Q}t})$. Truncating (4) at $T$ gives the finite-horizon integrated margin, in inverse minutes,

\begin{equation*}
\begin{aligned}
J_p(T)&=\int_0^TD_p(b)\,\frac{db}{b^{2}}\\
&=\;\smashoperator[l]{\sum_{t:\,Y_{\mathrm{C}t}=1}}p_t\big(\tfrac1{C_{\mathrm{C}t}}-\tfrac1T\big)_+\\
&\qquad -\:\smashoperator[l]{\sum_{t:\,Y_{\mathrm{Q}t}=1}}p_t\big(\tfrac1{C_{\mathrm{Q}t}}-\tfrac1T\big)_+,
\end{aligned}
\tag{5}\label{eq:5}
\end{equation*}

\noindent in which each success earns a non-negative credit relative to the horizon. For any $T$ at or beyond the latest recorded success,

\begin{equation*}
M_p=J_p(T)+\frac{S_p}{T}.
\tag{6}\label{eq:6}
\end{equation*}

Equation (6) says that the full margin is a horizon-limited part plus the success margin spread over the horizon. Because both parts depend on which tasks succeeded, and the split moves with $T$, we use it only as a sensitivity diagnostic (\hyperref[sec:6.5]{Section 6.5}; Supplement S2.6). $D(b)$ and $J(T)$ answer different questions: the first compares the share of recorded successes completed by a deadline; the second integrates credit up to a horizon.

\section{Data and shared methods}\label{sec:4}

\subsection{Source and agents}\label{sec:4.1}

We analysed session metadata from the public reduced release of A11y-CUA at a pinned revision (\refcite{ucb2026b}{UC Berkeley HCI, 2026b}; \refcite{gubbi2026b}{Gubbi Mohanbabu, Natalie, Kim, et al., 2026}). Each of 60 computer tasks was attempted once by each of eight sighted and eight blind or low-vision participants. Of the 480 sessions per cohort, 475 and 406 respectively were recorded successes, all with valid durations. Each task has one recorded run per agent and condition. We compared the default-condition runs of Claude Sonnet 4.5 and Qwen3-VL-32B-Instruct, using only recorded outcomes and start and end times. No participants were recruited, and no agent was re-run. The pinned release is the analysis source throughout; summaries printed in the source paper are kept separate, and their discrepancies with the release are reported, with possible explanations treated as hypotheses (Supplement S7).

\subsection{What the recorded quantities mean}\label{sec:4.2}

The comparison concerns protocol-specific recorded quantities under the original configurations and stopping rules, as documented by the source (\refcite{gubbi2026b}{Gubbi Mohanbabu, Natalie, Kim, et al., 2026}, \S{}\S{}3.1.3, 5.1) and the current dataset card (\refcite{ucb2026a}{UC Berkeley HCI, 2026a}); \hyperref[tab:1]{Table 1} summarises them. It does not establish that human and agent outcomes are equivalent or that any user benefits.

\begin{table*}[tbp]
\centering
\RLtablesetup
\caption{Recording semantics of the compared quantities.}\label{tab:1}
\begin{tabularx}{\textwidth}{@{}>{\raggedright\arraybackslash\hsize=0.428\hsize}X>{\raggedright\arraybackslash\hsize=1.605\hsize}X>{\raggedright\arraybackslash\hsize=1.217\hsize}X>{\raggedright\arraybackslash\hsize=0.749\hsize}X@{}}
\toprule
\textbf{Aspect} & \textbf{Human reference} & \textbf{Agents} & \textbf{Consequence for interpretation} \\
\midrule
Conditions & 8 blind or low-vision participants, all remote on the research team's laptops with varied assistive configurations; 8 sighted, 3 remote and 5 in person & default condition only; not run under the cohorts' assistive conditions & a reference describes people under particular conditions \\
Duration & elapsed time of each valid successful session; task median & elapsed time of the recorded run & session end, not first goal attainment \\
Stopping rule & predefined end state or about eight minutes & 50-step cap & durations are bounded differently \\
Outcome assessment & self-report after each session (current dataset card) & manual verification from recordings & assessment is not shown to be equivalent \\
Infra\-structure & --- & Qwen3-VL ran on the source team's servers & agent durations include infrastructure \\
Missing information & unsuccessful and invalid attempts carry no reference duration & known failures score zero; unknown outcomes are excluded & failures and unknowns are distinct \\
Deadlines & --- & retrospective cutoffs: a task counts if its recorded successful session ended by the cutoff & not runtime budgets or goal-attainment times \\
\bottomrule
\end{tabularx}
\end{table*}

The assessment descriptions rest on the current dataset card; the pinned release does not document assessment, so neither source establishes equivalent assessment in the frozen records. The source reports a ratio of mean event counts to mean duration about 3.2 times higher for default Qwen than for default Claude (Table 4 of the source), which is not an estimate of clock calibration or of isolated latency.

\subsection{Task support}\label{sec:4.3}

We call the set of tasks entering an analysis its task support. It was fixed by a funnel of 60 $\rightarrow$ 51 $\rightarrow$ 47 tasks. First, an AI-assisted review of task text and metadata variants, applying a conservative comparability criterion, removed 9 of the 60 tasks, leaving 51 candidates: 47 with exact text signatures and 4 accepted variants. The review was outcome-informed: it took place after agent outcomes and cohort-level summaries were known, though before task-level reference values were inspected, so we cannot exclude that this knowledge influenced which variants it judged non-comparable. Second, a coverage rule required at least four valid successful human durations per task in each cohort, which removed 4 more tasks and fixed the primary support of 47 tasks. The 43 of these with exact signatures form a nested sensitivity subset, not a further exclusion; matching signatures do not guarantee identical starting states or software versions. The coverage rule is distinct from the validity rule of the resampling in \hyperref[sec:5.1]{Section 5.1}, which needs only one valid duration per task and cohort.

Selection matters. The equal-weight margin, which uses no reference weights, moved from 0.0908 min\textsuperscript{\textminus1} on all 60 tasks to 0.0757 min\textsuperscript{\textminus1} on the 47 (\textminus{}16.6\%). Because the support reflects both the coverage rule and the review, that shift cannot be attributed to either alone, and it is separate from the reference weighting studied below.

The source paper excluded one blind and low-vision participant, who used both a magnifier and a screen reader, from its interaction analysis (\refcite{gubbi2026b}{Gubbi Mohanbabu, Natalie, Kim, et al., 2026}, \S{}3.1.2). Our reference targets the full observed cohort and deliberately retains all eight blind and low-vision participants, so that no participant is excluded after the fact on the basis of their assistive configuration.

\subsection{Analysis status and computation}\label{sec:4.4}

According to the archived analysis records, Study I was specified before task-level reference values were inspected; the frozen analysis contract that would authenticate this order was not located during revision, so the order is reported, not authenticated (Supplement S8). We report Study I's archived results; their aggregate arithmetic was rechecked by separately written code and verified by the authors. During revision, a controlled replay of the pinned participant-level records on the frozen support reproduced every archived Study I checkpoint (Supplement S8); it was run by the authors with their own code and is not an independent replication. Also during revision, four protocols frozen before their outputs governed the observed-reference analyses and their uncertainty and sensitivity checks, the review-decision bound, the document audit of Supplement S9, and the aggregate profile export and crossed resampling; all of these are post hoc. The full-profile and finite-horizon analyses of Study II were developed after the outcomes were known and are exploratory. All Study II certificates use exact rational arithmetic on archived agent completion times and counts.

\section{Study I: Changing the human reference}\label{sec:5}

\subsection{Method}\label{sec:5.1}

Equation (1) gives each agent's score under each reference, and (2) separates the reference change into scale and profile. The uncertainty we quantify concerns which observed people supply each reference: a \textbf{fixed-task, participant-only conditional resampling}. A whole-participant bootstrap (\refcite{efron1979}{Efron, 1979}), which follows the logic of the cluster bootstrap, whose consistency depends on how the clustered data are modelled (\refcite{field2007}{Field \& Welsh, 2007}), resamples eight complete participant histories with replacement within each cohort, keeping the tasks, their selection and the agent runs fixed; a draw is defined when every task keeps at least one valid successful duration in each cohort. An exact enumeration covers all 6,435 multiplicity vectors per cohort with their multinomial masses, conditional on both references being defined (joint probability 0.98442072); a Monte Carlo version retained 4,922 defined draws of 5,000. Both give conditional 95\% percentile summaries for the observed participants, not population confidence intervals, and neither captures uncertainty from sampling new tasks or new runs. No threshold for a practically important difference was set.

The analyses differ in when they were specified. The exact enumeration was added after the analysis was frozen. According to the archived records, alternative estimators, alternative success thresholds and single omissions of participants, tasks and categories were specified with the original analysis; these are deterministic sensitivity analyses, not task-sampling inference. The 43-task subset and the throughput control were added later, and a crossed task and participant resampling was added during revision (Supplement S4).

\subsection{Results}\label{sec:5.2}

Without any reference, the agents differed sharply. On the 47 tasks Claude recorded 38 successes in 246.4 total recorded minutes and Qwen 12 in 105.1 minutes, so Claude completed 0.154 and Qwen 0.114 successes per recorded minute, failure time included (Supplement S6). On the 12 shared successes Qwen's recorded sessions tended to end sooner: the geometric mean ratio of Qwen's to Claude's recorded duration was 0.52, a ratio that describes those tasks only.

\begin{figure*}[tp]
\centering
\includegraphics[width=\textwidth]{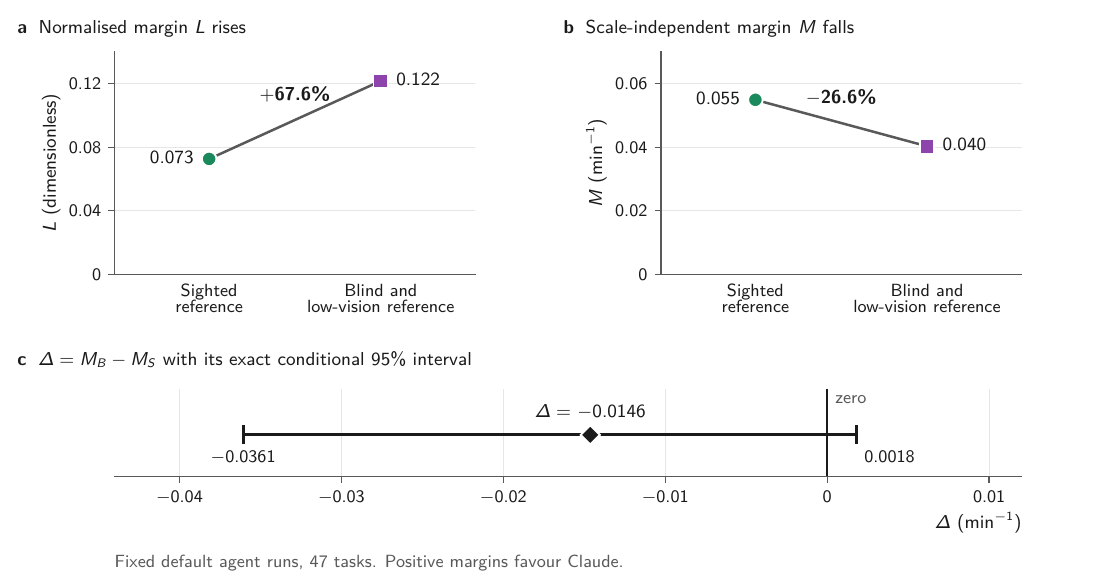}
\caption{Changing the human reference on fixed agent runs (47 tasks). (a) Normalised margin $L$, dimensionless, rises by 67.6\%. (b) Scale-independent margin $M$, per minute, falls by 26.6\%. (c) $\Delta=M_B-M_S$ with its exact conditional 95\% interval, which includes zero. The panels use separate axes because their units differ; each point is a single reference-level value, not a mean over participants.}\label{fig:1}
\par\smallskip\begin{minipage}{\textwidth}\altfont Alt text: Three panels with separate axes. Panel a: normalised margin 0.073 for the sighted reference and 0.122 for the blind and low-vision reference, labelled plus 67.6 percent. Panel b: scale-independent margin 0.055 and 0.040 per minute, labelled minus 26.6 percent. Panel c: a diamond at minus 0.015 per minute with an interval from minus 0.036 to plus 0.002 that crosses a vertical zero line.\end{minipage}
\end{figure*}

The scale and profile effects pulled in opposite directions (\hyperref[tab:2]{Table 2}; \hyperref[fig:1]{Figure 1}). The blind and low-vision reference was 2.284 times as long on average, which alone would have multiplied the normalised margin by 2.284. Its profile reduced the scale-independent margin by a factor of 0.734, so the normalised margin rose by 67.6\% ($2.2841790\times0.7337246=1.6759583$) while the scale-independent margin fell by 26.6\%. The scale factor reflects longer human durations, not improved agent behaviour. In a symmetric additive decomposition (Supplement S2.3), the profile component (\textminus{}0.0318) offset 39\% of the scale component (+0.0809).

\begin{table}[tbp]
\centering
\RLtablesetup
\caption{Measures on the 47-task primary support. Positive margins favour Claude.}\label{tab:2}
\begin{tabularx}{\columnwidth}{@{}>{\raggedright\arraybackslash\hsize=1.000\hsize}Xrr@{}}
\toprule
\textbf{Measure} & {\bfseries \begin{tabular}[b]{@{}r@{}}Sighted\\reference\end{tabular}} & {\bfseries \begin{tabular}[b]{@{}r@{}}Blind and low-vision\\reference\end{tabular}} \\
\midrule
Scale $m_g$, mean task reference duration (min) & 1.3223 & 3.0203 \\
$Q$, Claude (min\textsuperscript{\textminus1}) & 0.1641 & 0.1553 \\
$Q$, Qwen (min\textsuperscript{\textminus1}) & 0.1092 & 0.1150 \\
Score ratio, Claude to Qwen (dimensionless) & 1.5034 & 1.3505 \\
Scale-independent margin $M_g$ (min\textsuperscript{\textminus1}) & 0.0549 & 0.0403 \\
Normalised margin $L_g$ (dimensionless) & 0.0726 & 0.1218 \\
Weighted success margin $S_g$ (weighted share) & 0.5344 & 0.5265 \\
\bottomrule
\end{tabularx}
\par\smallskip
\begin{minipage}{\columnwidth}\fontsize{8bp}{10.5bp}\selectfont \emph{Note.} Without reference weights on the same support: equal-weight margin 0.0757 min\textsuperscript{\textminus1}; recorded successes 38 (Claude) and 12 (Qwen); successes per total recorded minute 0.1542 and 0.1142. $\Delta=M_B-M_S=-0.0146$ min\textsuperscript{\textminus1}, with conditional 95\% intervals [\textminus{}0.0361, +0.0018] (exact enumeration) and [\textminus{}0.0364, +0.0015] (4,922 Monte Carlo draws). Scales are means of task-level medians.\end{minipage}
\end{table}

Relative to equal task weights on the same support, the sighted profile reduced Claude's margin by 27.5\% and the blind and low-vision profile by 46.8\%. By (2), the negative $\Delta$ means that the reweighting from the sighted to the blind and low-vision profile was negatively associated with Claude's signed per-minute advantage; it does not imply that every more heavily weighted task carried a smaller difference. The effect of reweighting is bounded by the product of the total-variation distance between reference profiles and the range of signed task contributions, $|\Delta|\le\mathrm{TV}(p_S,p_B)(\max_t d_t-\min_t d_t)$ (Supplement S2.4a). The reported distance of 0.12776 and observed contrast imply a signed-contribution range of at least approximately 0.1145 min\textsuperscript{\textminus1}, illustrating that both a change in task weights and heterogeneity in task-level advantages are necessary for a nonzero profile contrast.

The direction of $\Delta$ was stable across the specified checks, but its size was not precisely determined. $\Delta$ stayed negative across estimators on the fixed support (\textminus{}0.0211 to \textminus{}0.0141 min\textsuperscript{\textminus1}), across success thresholds that change the support to 50 or 40 tasks (\textminus{}0.0167 and \textminus{}0.0096), on the nested 43-task subset (\textminus{}0.0166), and under every single-task, single-category and single-participant omission. The exact and the Monte Carlo participant-only conditional intervals both include zero, so resampling the observed participants is compatible with either sign. A post hoc crossed resampling that also redraws tasks from the fixed 47-task frame, with one common task draw for both cohorts and agents, gave the interval [\textminus{}0.0638, +0.0249] among 4,944 defined draws of 5,000, which also includes zero (Supplement S4). It resembles resampling rows and columns separately (\refcite{owen2007}{Owen, 2007}) but uses a nonlinear, success-conditioned reference estimator and conditions on a different defined-draw event; it does not replace the primary interval, and none of these intervals is a population confidence interval.

The agents' order is a separate question from the size of $\Delta$. On the primary support all 4,922 defined Monte Carlo draws favoured Claude under both references, and exact enumeration gave zero conditional probability that the references ordered the agents oppositely; on the nested 43-task subset that probability was 0.074\%. The contrast is more fragile to recorded outcome labels than the order: relabelling two recorded agent successes as failures can make the observed contrast non-negative, whereas eight relabellings (sighted) and six (blind and low-vision) are needed to remove Claude's positive margin (Supplement S5). Under a hypothetical model in which each recorded agent duration changes independently by a relative amount, with references, labels and support fixed, Claude's strict lead in $M$ is guaranteed for every change below about 14.91\% (blind and low-vision reference) and 20.11\% (sighted reference). The opposing directions of the changes in $L$ and $M$ are jointly certified for perturbations below 2.69\%, or below 3.94\% (conservatively rounded) conditional on the compatible-support and event-count premises of Study II; these joint thresholds are sufficient rather than sharp. None of these is an estimate of timing or labelling error.

Where does the reduction come from? Both agents recorded successes on 12 tasks, Claude alone on 26, Qwen alone on none, and neither on 9. The shared successes contributed \textminus{}0.00780 min\textsuperscript{\textminus1} to $\Delta$ and the Claude-only successes \textminus{}0.00683 min\textsuperscript{\textminus1}, mostly through a within-stratum composition that weighted more heavily the tasks on which Claude's recorded sessions were longer; these terms are not identified pure duration effects (Supplement S2.7).

\subsection{Interpretation}\label{sec:5.3}

Study I resolves the opening puzzle. A reader shown only the 67.6\% rise in the normalised margin would conclude that the agents differed more under the blind and low-vision reference; in scale-independent terms they differed less, although the conditional interval for $\Delta$ includes zero. Scale is the most visible property of a reference, yet it multiplies both agents' scores alike and leaves their ratio untouched. The unit-free score ratio still responds to the less visible profile: it falls from 1.5034 to 1.3505 (\hyperref[tab:2]{Table 2}), so this complementary comparator agrees in direction with the additive margin, although it answers a different question. Neither is a statement about the participants: as \hyperref[sec:2.4]{Section 2.4} notes, the durations describe study conditions, not abilities, and the weights are not task importance or accessibility need.

\section{Study II: The time criterion on the same runs}\label{sec:6}

Equation (4) turns the reference question into a question about time. The scale-independent margin integrates $D_p(b)$ over all deadlines; Study II looks at that integrand directly. We first describe the observed completion profiles, then the guarantees over hypothetical weight families, the size of the deadline dependence, a finite-horizon diagnostic and two external boundary cases. This is a presentation order: the observed-reference profiles were computed after the family results (\hyperref[sec:4.4]{Section 4.4}).

\subsection{Method}\label{sec:6.1}

At deadline $b$, a task is a timely discordance for Claude if Claude's recorded successful session ended by $b$ and Qwen's did not, and conversely for Qwen. $D_p(b)$ is Claude's weighted share of discordances minus Qwen's. Deadlines are inclusive ($C\le b$) and retrospective: they were applied afterwards to recorded end times, not imposed during the runs. The sign of $D_p$ is constant between completion times, so it is determined at zero and at the 53 distinct successful completion times of the two agents on the 51 candidate tasks (54 knots). We count strict sign changes and ignore ties.

For the guarantees, we used only the reviewed candidate ledger, its published categories and the agent records to enumerate every 47-task subset of the 51 candidates that matches the archived category and joint-outcome counts, which yields 635 compatible supports. The primary support satisfies the same constraints, so it is one of them, and a statement certified for all 635 holds for it. We consider fixed, strictly positive, normalised task weights in two families: every positive weighting, which includes both observed reference profiles, and bounded families defined by the ratio of the largest to the smallest weight. At a deadline where Claude has $A$ timely discordances and Qwen has $B$, every weighting with ratio at most $\rho$ (closed cap, $\rho\ge1$) gives Claude a strict lead if and only if $A>\rho B$; at $A=\rho B$ an admissible weighting ties. Every weighting with ratio below $\rho$ (strict cap, $\rho>1$) gives Claude a strict lead if and only if $A>0$ and $A\ge\rho B$. The conditions for Qwen follow by symmetry (Supplement S3.1). A leader is certified at a deadline when its condition holds on every compatible support; a deadline where both counts are zero on every support is a certified tie, and any other deadline is uncertified, which is not a tie. Weights are held fixed across deadlines.

\subsection{The observed completion profiles}\label{sec:6.2}

\begin{figure*}[tp]
\centering
\includegraphics[width=\textwidth]{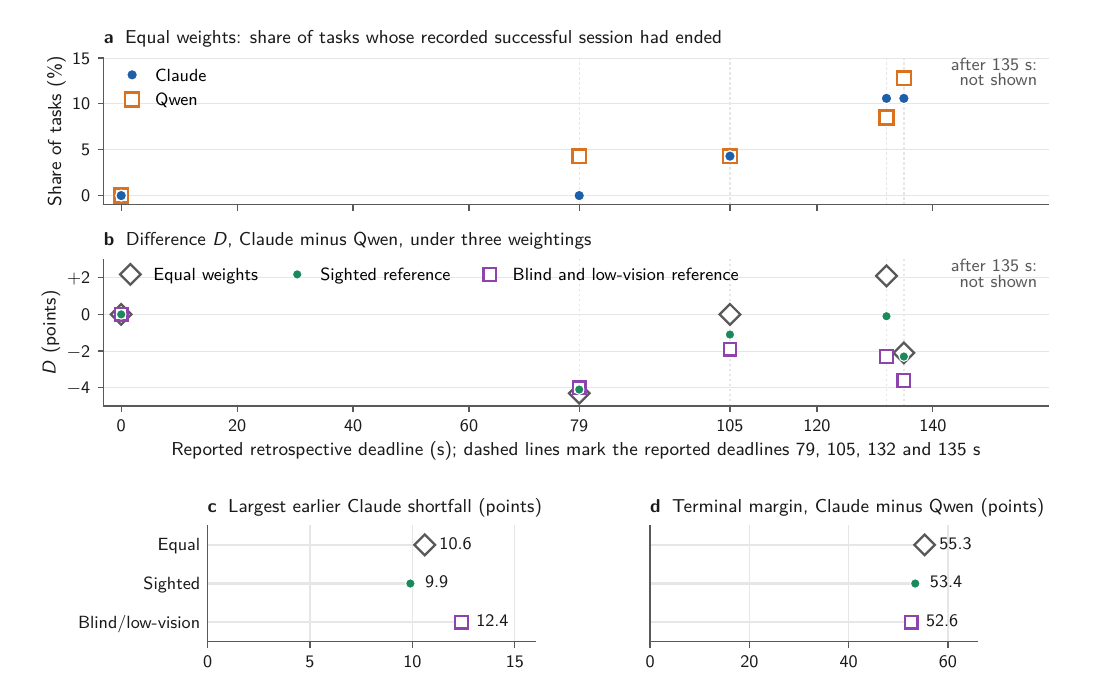}
\caption{Selected completion-profile values and comparative shortfalls on the primary support (47 tasks; post hoc). (a) Equal-weight share of tasks whose recorded successful session had ended by each reported retrospective deadline. (b) Difference $D$, Claude minus Qwen, in percentage points under equal, sighted and blind and low-vision weights; positive values favour Claude. (c) Largest earlier Claude shortfall and (d) terminal margin, Claude minus Qwen, in percentage points under the same weightings. Early markers show only reported deadlines; intermediate states are omitted under a disclosure-reduction rule, and 39 successful completion events (33 Claude, 6 Qwen) lie after the last intermediate marker. Terminal margins and largest earlier shortfalls are separate summaries, not connected time-series observations.}\label{fig:2}
\par\smallskip\begin{minipage}{\textwidth}\altfont Alt text: Four panels. Panels a and b share a seconds axis with markers only at 0, 79, 105, 132 and 135 seconds. Panel a: equal-weight Claude share 0, 0, 4.3, 10.6 and 10.6 percent; Qwen 0, 4.3, 4.3, 8.5 and 12.8 percent. Panel b: Claude minus Qwen between minus 4.3 and plus 2.1 points under all three weightings, and negative under all three at 79 seconds. Panel c: largest earlier Claude shortfall 10.6 points (equal weights), 9.9 (sighted) and 12.4 (blind and low-vision). Panel d: terminal margin 55.3, 53.4 and 52.6 points.\end{minipage}
\end{figure*}

\hyperref[fig:2]{Figure 2} shows selected values of the observed completion profiles on the primary support and two summaries of them. Exact weighted steps at public agent completion times could reveal task-level reference weights, so the profiles were exported only at deadlines between groups of completions that each contain no single agent completion alone, under a rule fixed before the export (Supplement S3.10). Under equal weights, Qwen's recorded successful sessions had ended on 2 of the 47 tasks by 79 s and Claude's on none; by 105 s each agent's had ended on 2; by 132 s Claude's on 5 and Qwen's on 4; by 135 s Claude's on 5 and Qwen's on 6; and by the end of the runs Claude's on 38 and Qwen's on 12. At 60 s Qwen led under equal weights by 2/47 tasks (4.3 percentage points); at the end Claude led by 26/47 (55.3 points). Both references show the same early Qwen lead and late Claude lead, with differences of a few points in between; the 39 completions after 135 s are not shown.

\begin{figure*}[tp]
\centering
\includegraphics[width=\textwidth]{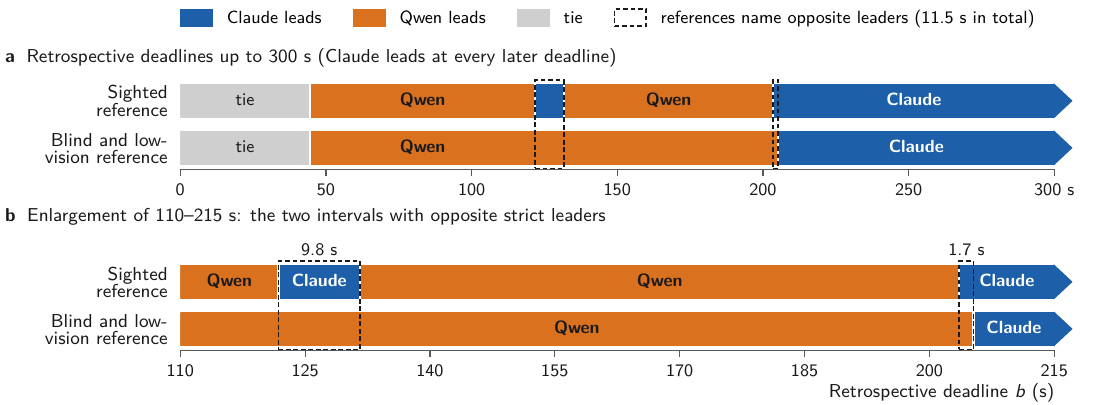}
\caption{Strict leader by retrospective deadline under the two observed references (47 tasks; post hoc): the agent with the larger reference-weighted share of recorded successful sessions ended by each deadline. Dashed boxes mark the two intervals, 11.5 s in total, in which the references name opposite leaders. Boundaries are rounded to 0.1 s; deadlines were not imposed during the runs. Both references lie outside the ratio-below-2 family of \hyperref[fig:4]{Figure 4}.}\label{fig:3}
\par\smallskip\begin{minipage}{\textwidth}\altfont Alt text: Two horizontal timelines from 0 to 300 seconds, one per reference, each tied until 44.5 seconds. The sighted timeline then shows Qwen, Claude, Qwen and Claude; the blind and low-vision timeline shows Qwen until 205.3 seconds and then Claude. An enlarged panel marks the 9.8-second and 1.7-second intervals in which the timelines disagree.\end{minipage}
\end{figure*}

\emph{The observed references (post hoc).} Both observed profiles were computed during revision from the pinned participant-level release under a frozen protocol, exporting only aggregates (Supplement S3.10). The sighted reference produces three strict leader changes: Qwen leads from 44.5 s, Claude from 121.8 s, Qwen again from 131.6 s and Claude from 203.6 s. The blind and low-vision reference produces one: Qwen leads from 44.5 s and Claude from 205.3 s. The two references therefore name opposite leaders for 11.5 s in total, in the 9.8-second band from 121.8 s and for 1.7 s from 203.6 s, and the same leader at every other deadline after 44.5 s (\hyperref[fig:3]{Figure 3}). The choice of reference thus decides between one leader change and three, although the two disagree only briefly. These counts describe one support and two fixed profiles; they are not a guarantee, and with one run per task and agent their recurrence cannot be assessed.

How firmly do the two counts rest on the eight people in each cohort? Under the conditional whole-participant resampling of Study I, the sighted reference gives three changes with probability 0.77 and five or more with probability 0.23, and the blind and low-vision reference gives one change with probability 0.85. The two counts differ with probability 0.89, and the references name opposite leaders at some deadline with probability 0.985 (median 13.5 s; 95\% interval 1.6--37.4 s). The three-versus-one pattern, the sign of $\Delta$ and a period of disagreement hold on every one of the 4,096 supports that a task review could produce (\hyperref[tab:3]{Table 3}). Removing any two of the 47 tasks keeps the sighted count larger in 865 of 1,081 cases. It is more sensitive to agent outcome labels: of the 50 single relabellings of a recorded success as a failure, five reverse or remove the ordering of the two counts (Supplement S3.10).

\subsection{Guarantees over hypothetical weight families}\label{sec:6.3}

The guarantees ask what every weighting in a stated family must produce on every support compatible with the archived counts; \hyperref[tab:3]{Table 3} separates the constructions, which are easily confused.

\begin{table*}[tbp]
\centering
\RLtablesetup
\caption{Constructions used in Study II and their domains.}\label{tab:3}
\begin{tabularx}{\textwidth}{@{}>{\raggedright\arraybackslash\hsize=0.490\hsize}Xr>{\raggedright\arraybackslash\hsize=1.837\hsize}X>{\raggedright\arraybackslash\hsize=0.673\hsize}X@{}}
\toprule
\textbf{Construction} & \textbf{Number} & \textbf{Domain} & \textbf{Role} \\
\midrule
Count-compatible supports & 635 & 47 of the 51 candidates, matching the archived category counts and joint outcomes (12 both, 26 Claude only, 0 Qwen only, 9 neither); includes the primary support & deterministic certificate family \\
Review-decision supports & 4,096 & the 43 coverage-eligible exact-signature tasks always kept; each of the 12 eligible variants kept or dropped; 43 to 55 tasks & sensitivity to the outcome-informed review \\
Hypothetical weight caps & 4 & fixed positive normalised weights whose largest-to-smallest ratio is at most 1, 1.5, 2 or 3 & robustness to weighting; not user priorities \\
Observed reference weights & 2 & ratios of about 10 (sighted) and 13 (blind and low-vision) & outside every evaluated cap \\
\bottomrule
\end{tabularx}
\end{table*}

\begin{figure*}[tp]
\centering
\includegraphics[width=\textwidth]{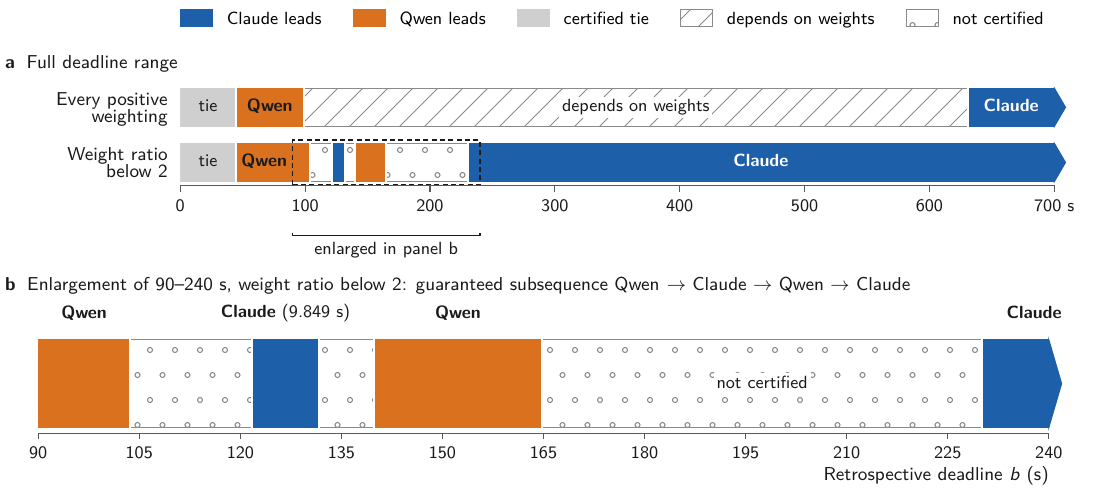}
\caption{Guaranteed leaders over hypothetical weight families (47 tasks; 635 compatible supports). (a) Leader in the weighted share of recorded successful sessions ended by each retrospective deadline; deadlines were not imposed during the runs. Upper strip: every positive weighting. Lower strip: weightings with ratio below 2, including uncertified intervals. (b) Enlargement of 90--240 s, marking the 9.849-second central Claude band. In panel a, hatching marks weight-dependent intervals and dots mark uncertified intervals.}\label{fig:4}
\par\smallskip\begin{minipage}{\textwidth}\altfont Alt text: Panel a shows two horizontal strips over a deadline axis from 0 to 700 seconds. Every positive weighting: certified tie to about 44.5 s, Qwen to about 98.9 s, depends on weights to about 631 s, then Claude. Weight ratio below 2: tie, Qwen to about 103.6 s, not certified, Claude from about 121.8 to 131.6 s, not certified, Qwen from about 139.8 to 164.8 s, not certified, then Claude from about 230.1 s. Panel b enlarges 90 to 240 seconds.\end{minipage}
\end{figure*}

Under every positive weighting the time axis falls into four regions (\hyperref[tab:4]{Table 4}, first column; Figure 4a): a certified tie before about 44.5 s, Qwen from 44.5 s, a weight-dependent region from 98.9 s, and Claude from 631.0 s. At 60 s, therefore, Qwen led under every positive weighting on every compatible support. In the weight-dependent region suitable weights can make either agent lead, or tie, at any one deadline, although no single fixed weighting can select an arbitrary sequence of leaders. Weightings with ratio below 2 have four strict-leader regions (\hyperref[tab:4]{Table 4}, second column), which make Qwen, Claude, Qwen, Claude a guaranteed subsequence of every such weighting's leader sequence.

\begin{table}[tbp]
\centering
\RLtablesetup
\caption{Leader in the weighted share of recorded successful sessions ended by each retrospective deadline (47 tasks; all 635 compatible supports). Intervals include their left endpoint and exclude their right; boundaries are rounded (exact values in Supplement S3).}\label{tab:4}
\begin{tabularx}{\columnwidth}{@{}>{\raggedright\arraybackslash\hsize=1.000\hsize}X>{\raggedright\arraybackslash\hsize=1.000\hsize}X>{\raggedright\arraybackslash\hsize=1.000\hsize}X@{}}
\toprule
\textbf{Deadline interval (s)} & \textbf{Every positive weighting} & \textbf{Weightings with ratio < 2} \\
\midrule
0 -- 44.5 & certified tie & certified tie \\
44.5 -- 98.9 & Qwen & Qwen \\
98.9 -- 103.6 & depends on weights & Qwen \\
103.6 -- 121.8 & depends on weights & not certified \\
121.8 -- 131.6 & depends on weights & Claude \\
131.6 -- 139.8 & depends on weights & not certified \\
139.8 -- 164.8 & depends on weights & Qwen \\
164.8 -- 230.1 & depends on weights & not certified \\
230.1 -- 631.0 & depends on weights & Claude \\
from 631.0 & Claude & Claude \\
\bottomrule
\end{tabularx}
\end{table}

Let $k(\rho)$ be the minimum number of strict leader changes, ties ignored, over all fixed positive weightings whose ratio is at most $\rho$. On every compatible support, $k(\rho)=3$ for $1\le\rho<2$ and $k(\rho)=1$ for $\rho\ge2$; for strict bounds (ratio below $\rho$) the minimum is three when $1<\rho\le2$ and one when $\rho>2$, so a strict cap of exactly 2 still gives three (proof in Supplement S3.3). Both minima are attained. Below 2, the certified regions force at least three changes and equal weights give exactly three. At 2, a constructed weighting that doubles the weight of the shared successes Qwen completed strictly before Claude (ten on every support) leaves a single change on all 635 supports; it depends on the outcomes and is not a recommended profile. Above 2, other admissible weightings may still change the leader several times.

A certified change can be small. The central certified Claude band lasts 9.8485 s, and at closed cap 1.9 the smallest guaranteed Claude lead within it is 0.233 percentage points (Supplement S3.3). With closed caps from 1.5 up to but excluding 2, three changes survive whenever each successful duration moves independently by less than 4.92 s, half that band (Supplement S3.6); this radius belongs to a hypothetical perturbation model, not an estimate of clock error.

The families are hypothetical. At closed ratio cap two, the smallest possible Claude reciprocal score over the family and all compatible supports is 0.1647145 min\textsuperscript{\textminus1}, above both observed scores (0.1640947 and 0.1553347), so under the archived score semantics and the compatibility premise both observed profiles lie outside the closed cap-two family. Computed directly, their largest task medians are about 10 and 13 times the smallest, so they lie outside every evaluated cap: human durations vary too much across tasks for either reference to resemble a near-uniform weighting, and the guarantee of three changes does not transfer to them.

\subsection{How large is the deadline dependence?}\label{sec:6.4}

A certified sign says nothing about size. At 60 s Qwen's lead is 4.3 percentage points at equal weights and between 2.2 and 8.2 points across the closed cap-two family. If an evaluator selects the terminal winner, Claude, its largest retrospective timely-success shortfall is 10.64 points at equal weights, rising to 17.65, 23.64 and 33.33 points at closed caps 1.5, 2 and 3; the maxima lie in two intervals within approximately 145--154 s, and each cap value is a pointwise worst case that no single weighting need attain at every deadline. A shortfall of at least 10 points is certain for only 5.8 s at equal weights and never at larger caps. From approximately 203.6, 209.2, 230.1 and 314.4 s at the same four caps no Qwen strict lead is possible (Supplement S3.8). Under the observed references, Claude's largest shortfall is 9.9 points (sighted) and 12.4 points (blind and low-vision), with conditional 95\% resampling intervals of 8.8--11.2 and 9.9--15.3 points; a shortfall of at least 10 points lasts 32.1 s under the blind and low-vision reference and never occurs under the sighted one (Supplement S3.10).

Selecting Qwen instead carries a much larger shortfall: choosing Qwen forgoes at least 38.24 points of terminal success at cap two. Within each of the four evaluated closed cap families, selecting Claude also gives the lower average shortfall for every fixed admissible weighting and compatible support under an illustrative uniform distribution of deadlines up to the latest recorded success (Supplement S3.8). That distribution is a scenario for comparison, not a measured preference. These comparisons concern two fixed configurations and the recorded timely-success criterion; none of them measures user loss or identifies a deployment policy.

\subsection{A finite horizon (exploratory)}\label{sec:6.5}

Integrated credit and a deadline share answer different questions, and (6) shows how they part. Every horizon of 11.2 minutes or more lies beyond the latest recorded success (671.5 s across all 120 default-condition runs), so a 12-minute deadline counts every recorded success and Claude leads on the deadline share under both references, by 53.4 and 52.6 percentage points. Yet the finite-horizon integrated margin at 12 minutes is +0.0104 min\textsuperscript{\textminus1} under the sighted reference and \textminus{}0.0036 min\textsuperscript{\textminus1} under the blind and low-vision reference (Supplement S2.8, Figure S2.8). The negative value is a property of horizon-relative reciprocal credit, not a deadline at which Qwen completed more weighted tasks. It is not resolved by the reference uncertainty: its conditional 95\% interval, \textminus{}0.0184 to +0.0111 min\textsuperscript{\textminus1}, includes zero, and it is negative on 2,744 of the 4,096 review-decision supports (Supplement S3.10).

It also depends on the horizon convention. If each reference's horizon is the same multiple of its own scale, matching the 12-minute sighted horizon gives the blind and low-vision reference 27.41 minutes and positive margins under both. A hypothetical relative timing perturbation of about 1.315\% would remove the common-horizon opposite signs, against 14.91\% for the full-margin order (Supplement S2.8). On the saturated common-clock domain $T\geq11.2$ minutes, the between-reference contrast $J_B-J_S=\Delta-(S_B-S_S)/T$ remains negative, so the horizon changes the agents' order under one reference, not the direction of the reference effect. No horizon was pre-specified, so none of these values is a primary result; a third, task-relative convention is discussed in Supplement S2.9, where its curve could not be recovered.

\subsection{Boundary conditions and repeat variation}\label{sec:6.6}

Two released-record cases, specified after two earlier candidate releases proved unusable (Supplement S3.8), ask whether the deadline dependence is universal and whether a leadership pattern recurs across repeats (\hyperref[tab:5]{Table 5}). Neither involves human references, so neither replicates Study I, and both use the same 361 OSWorld tasks, so they are not independent samples.

\begin{table*}[tbp]
\centering
\RLtablesetup
\caption{Two external cases (agent-only; equal task weights unless stated).}\label{tab:5}
\begin{tabularx}{\textwidth}{@{}>{\raggedright\arraybackslash\hsize=1.140\hsize}X>{\raggedright\arraybackslash\hsize=1.140\hsize}X>{\raggedright\arraybackslash\hsize=0.580\hsize}X>{\raggedright\arraybackslash\hsize=1.140\hsize}X@{}}
\toprule
\textbf{Case} & \textbf{Recorded result} & \textbf{Methodological lesson} & \textbf{Retained limitation} \\
\midrule
OSWorld-Verified: Claude Sonnet 4.5 against Qwen2.5-VL-32B-Instruct at 100 and 15 steps (\refcite{xie2024}{Xie et al., 2024}; \refcite{xlangai_nd}{xlangai, n.d.}) & 217 vs 12 full successes on 360 known-verdict tasks; 151 vs 10 on 361; on the recorded action-span criterion the terminal winner never trails & terminal reporting can preserve the direction of a comparison & different Qwen model; first-to-last action span, not session duration; harness revisions probably differ and are unrecorded; one excluded 100-step pair; zero-span successes \\
Gelato-30B-A3B against GTA1-32B: 361 tasks, three released trials each (\refcite{awadalla2025}{Awadalla et al., 2025}; \refcite{yang2025}{Yang et al., 2025}) & 613 vs 595 full successes of 1,083; pooled terminal margin 1.66 points; one pooled leader change; 0 to 7 changes across 49 dependent trial subsets; terminal difference between repeats of one configuration up to 2.49 points & pooled profiles can conceal repeat variation & executed-action budget, not time; harness shared according to the source; trials not matched seeds \\
\bottomrule
\end{tabularx}
\end{table*}

In the OSWorld-Verified case terminal reporting preserved the identity of a non-trailing configuration, though not the size or timing of its advantages; two fixed-verdict sensitivities, for a historical harness pause and the excluded pair, leave Claude never behind without correcting the historical clocks (Supplement S3.8). In the repeated-run case the pooled terminal margin is smaller than the largest difference between two repeats of one configuration, and the early leader split 25 to 24 across the dependent subsets; the source authors' one-directional outcome corrections leave one pooled change (Supplement S3.9). This is repeat variation on an action axis, not in time.

\subsection{Interpretation}\label{sec:6.7}

On every support compatible with the archived counts, the leader depends on the deadline for every weighting whose largest-to-smallest ratio is below two, so the early leader is not an artefact of a particular weighting. The statement covers the primary support; it does not describe the observed references, which lie outside the family and which themselves gave three changes and one. The dependence is bounded. Across each evaluated closed weight-cap family, the terminal winner has the smaller maximum possible shortfall; under the illustrative uniform-deadline distribution on the stated finite range, it also has the smaller average shortfall for every admissible fixed weighting and compatible support. The OSWorld-Verified case shows that such alternation is not universal, and the repeated-run case shows that a count from one run per task need not recur. The cases cannot isolate why the patterns differ: benchmark, model pairing, harness and clock all differ.

\section{Discussion}\label{sec:7}

\subsection{What a single human-normalised number folds together}\label{sec:7.1}

Equation (4) ties the two studies together: the scale-independent margin integrates the difference between completion profiles over all deadlines, with tasks weighted by the reference profile and deadlines by $b^{-2}$. A single human-normalised number therefore folds together five choices: the reference scale, the task support, the relative task weights, the outcome semantics and the time criterion. Four of them were consequential here, and each acts on something different. The reference scale changes the magnitude of the score, which is why the normalised margin rose by two-thirds even though the profile pulled against it. The task support decides which differences are available to weigh at all; selection alone trimmed the unweighted margin by a sixth. The relative task weights decide how those differences combine, which is why the scale-independent margin fell by a quarter. The time criterion can change which agent appears ahead: on every compatible support Qwen led at a 60-second deadline, and under the blind and low-vision reference, horizon-relative credit at 12 minutes favoured Qwen even though every recorded success had ended by then.

The weights and the time criterion interact task by task: at a fixed deadline, a change of task weights moves $D_p$ only through tasks on which the two agents' timely-success indicators differ. Whether a finite horizon then separates the references depends on whether it is fixed on the clock or scaled to each reference, which is Study I's scale-versus-profile choice in another form.

\subsection{A decision-first reporting workflow}\label{sec:7.2}

Order matters, because a criterion chosen after the results are known can select the answer. We propose six stages; Supplement S9 lists the corresponding fields as a reusable instrument that complements the human-baseline checklist of \refcite{wei2025}{Wei et al. (2025)} rather than replacing it.

\begin{enumerate}
\item \emph{Define the objective and fix the criterion.} State the intended users, the decision the comparison informs and the outcome that matters. Before inspecting outcomes where possible, specify the primary completion criterion, any deadline or budget, and a decision tolerance, or record that no tolerance is justified; take these from the research question or documented requirements, or label them as illustrative scenarios.
\item \emph{Establish comparable evidence.} Document task support and versions, agent and harness configurations, clock endpoints, outcome definitions, exclusions and missing observations, stopping rules and runs per task; if two clocks cannot be shown to measure the same interval, restrict the claim to a defensible axis.
\item \emph{Construct the reference.} Name the cohort and why it is relevant, its assistive conditions, the eligible attempts and the duration estimator, and report scale and profile separately (\hyperref[tab:2]{Table 2}); duration-derived weights are not importance weights.
\item \emph{Compute the specified comparison.} Compute the criterion fixed in stage 1 (terminal share, timely share at stated deadlines, a reciprocal-duration or horizon-integrated margin, or an action-budget profile when the question concerns executed actions, which does not substitute for elapsed time), and disaggregate the quantities that could change its interpretation.
\item \emph{Assess sensitivity, materiality and repeat support.} Examine the sensitivities relevant to the question, keeping observed profiles apart from hypothetical weight families, and report the size and duration of any deadline-specific deficit, repeat variation and conditional uncertainty. Not every study needs every certificate used here.
\item \emph{Communicate.} Separate conclusions that are stable across the evaluated choices from those that are conditional on one criterion or sensitive to weighting or repetition, and from questions the evidence cannot answer. Record for each whether it was specified prospectively, retrospectively or post hoc, and its basis. The output is the report, not a new scalar.
\end{enumerate}

Five fields (4 and 9--12) add explicit reporting requirements not directly requested by the checklist of \refcite{wei2025}{Wei et al. (2025)} in our mapping, while extending its broader concerns with comparability, uncertainty and robustness; each follows from a result here: \emph{reference scale and profile}, because they moved the margins in opposite directions (Study I); \emph{completion criterion}, because the 60-second and terminal criteria named different leaders; \emph{decision tolerance}, because whether a 10.6-point shortfall matters cannot be read from the records; \emph{weighting robustness}, because guarantees over a family do not transfer to the observed profiles; and \emph{comparative materiality}, because a certified leader change can be as small as 0.233 points. \hyperref[tab:6]{Table 6} is the worked report for this comparison, ordered by stage. Its last column gives each entry's basis, as defined in the caption; rows in italics are the evaluator's own choices, which here were made retrospectively and serve as illustrations. Basis is not chronology, which the text states separately.

\begin{table*}[tbp]
\centering
\RLtablesetup
\caption{Worked report for this comparison. Basis: O = observed runs and references; G = guarantee over a stated hypothetical weight family on all 635 compatible supports, including the primary support; W = constructed witness; E = exploratory diagnostic; R = source-reported, not independently verified; H = hypothetical or illustrative choice.}\label{tab:6}
\begin{tabularx}{\textwidth}{@{}>{\raggedright\arraybackslash\hsize=0.609\hsize}X>{\raggedright\arraybackslash\hsize=1.875\hsize}X>{\raggedright\arraybackslash\hsize=1.016\hsize}X>{\raggedright\arraybackslash\hsize=0.500\hsize}X@{}}
\toprule
\textbf{Stage and field} & \textbf{This comparison} & \textbf{Ambiguity removed} & \textbf{Basis} \\
\midrule
1. \emph{Objective, criterion and tolerance} & \emph{methodological comparison; no deployment decision or empirically justified decision tolerance; retrospective criteria and hypothetical tolerance scenarios are reported with their analysis status} & which question the comparison answers & H \\
2. Eligible support & 47 of 60 tasks; equal-weight margin 0.0908 $\rightarrow$ 0.0757 min\textsuperscript{\textminus1} & selection versus weighting & O \\
2. Outcome semantics and stopping & human self-report and agent manual verification per current documentation; about 8 min versus 50 steps & what counts as success & R \\
2. Duration and repeat support & elapsed session time from recorded timestamps; one run per task and agent, recurrence not assessable & session end versus goal attainment; whether a pattern would recur & O \\
3. Reference cohort and construction & 8 sighted; 8 blind or low-vision (all retained by design); medians of valid successful sessions per task & which people and attempts define ``human'' & O \\
3. Scale and profile & 1.32 versus 3.02 min; $L$ +67.6\%, $M$ \textminus{}26.6\%; $\Delta$ interval includes zero & scale versus profile & O \\
4. \emph{Time criterion} & \emph{60 s retrospective cutoff}: Qwen leads under every positive weighting; \emph{terminal success}: Claude, 38 versus 12 & which time question is asked & H; G, O \\
4. \emph{Horizon} & \emph{12 min common clock}: $J$ +0.0104 / \textminus{}0.0036 min\textsuperscript{\textminus1}, the latter's 95\% interval includes zero; reversal removed by $\approx$1.3\% timing perturbation; absent under reference-scaled horizons & integrated versus pointwise credit & H; E \\
5. Robustness to weights & $\geq$ 3 leader changes for every weighting with ratio < 2; minimum one at closed cap 2 (constructed witness); observed references, post hoc: 3 (sighted), 1 (blind and low-vision) & whether the leader depends on weights & G, W, O \\
5. Size of deadline dependence & Claude's worst shortfall 10.6 points (equal weights), 23.6 (closed cap 2), at 145--154 s; observed references 9.9 and 12.4 & whether a leader change matters & G, O \\
5. Fixed-choice consequence & choosing Qwen forgoes $\geq$ 38.2 points of terminal success (closed cap 2); under an illustrative uniform-deadline distribution the average favours Claude for every admissible weighting & what a terminal-only choice risks & G; H (distribution) \\
\bottomrule
\end{tabularx}
\end{table*}

Stages 1 and 5 change the conclusion. At a retrospective 60-second deadline, chosen for illustration after the outcomes were inspected (Supplement S3.4), Qwen led under equal weights by 2/47 tasks (4.3 percentage points); by the end of the runs Claude led by 26/47 (55.3 points). An evaluator who needs assistance within about a minute and one studying eventual completion would describe the same sessions differently, each correctly for their own question, subject to \hyperref[tab:1]{Table 1}. This is not evidence about a 60-second stop imposed during the runs, and neither comparison recommends a deployment (\hyperref[tab:7]{Table 7}).

\begin{table*}[tbp]
\centering
\RLtablesetup
\caption{Worked decisions on the same recorded runs (47 tasks). Each row is an evaluation objective an evaluator might hold; the deadline is hypothetical and retrospective, not imposed during the runs.}\label{tab:7}
\begin{tabularx}{\textwidth}{@{}>{\raggedright\arraybackslash\hsize=0.717\hsize}X>{\raggedright\arraybackslash\hsize=0.590\hsize}X>{\raggedright\arraybackslash\hsize=1.353\hsize}X>{\raggedright\arraybackslash\hsize=1.341\hsize}X@{}}
\toprule
\textbf{Objective} & \textbf{Criterion} & \textbf{What these records show} & \textbf{Supported conclusion} \\
\midrule
Early recorded success (hypothetically, within about a minute) & Share of recorded successful sessions ended by 60 s & Qwen ahead under every positive weighting on every compatible support; by 2/47 tasks (4.3 points) under equal weights & Qwen led at this retrospective deadline; the sign, not the size, holds for every weighting; not a runtime experiment \\
Eventual recorded success & Terminal success & Claude 38, Qwen 12 & Claude \\
Integrated reciprocal credit & $M_g$ over all deadlines & Positive under both references; $\Delta$ interval includes zero & Claude under both references; size of the reference effect uncertain \\
Integrated credit up to a common horizon & $J_g(12)$ & +0.0104 (sighted) and \textminus{}0.0036 min\textsuperscript{\textminus1} (blind and low-vision; 95\% interval includes zero); exploratory & Depends on the reference and the horizon convention \\
Deployment for a user group & None available & No user deadlines, tolerances or repeated runs; assistive-condition runs not included in this analysis & Insufficient evidence for a deployment decision \\
\bottomrule
\end{tabularx}
\end{table*}

Materiality then decides whether a leader change matters. The terminal winner's largest timely-success shortfall is 5 of 47 tasks (10.6 points) under equal weights and 23.6 points across the closed cap-two family, a family that excludes both observed reference profiles. Take a hypothetical tolerance to mean that a deficit no greater than it is acceptable. A purely hypothetical tolerance of 5 points, taken from the 1-, 5- and 10-point scenario grid predeclared in Supplement S3.8, is not met under equal weights, because the largest shortfall, 10.64 points, exceeds it; descriptively, on every compatible support the shortfall is at least 5 points for about 33 s. A tolerance of 15 points, chosen after the shortfalls were known, is met under equal weights but cannot be certified for the cap-two family, whose value is a pointwise worst case, not the profile of any one weighting (\hyperref[sec:6.4]{Section 6.4}). Neither figure is a measured user requirement; where none is documented, ``criterion specified, tolerance unavailable'' is a valid entry.

Terminal reporting therefore suffices to identify a non-trailing configuration when, for the weights an evaluator admits, the terminal winner has no strict deficit at any deadline of interest, as on the recorded action-span criterion in the OSWorld-Verified case. It is also a defensible simplification for an evaluation decision when every relevant deficit is no greater than a justified tolerance. Even then, a terminal ranking alone does not convey timing, margin size, uncertainty or repeat variation. The accessibility-benchmark profiles do not meet the first condition across the full observed deadline range, and the second cannot be assessed because no justified decision tolerance is available. An evaluator concerned with early recorded success should report the deadline profile, whereas one concerned with eventual recorded success can report terminal success, making the omitted early deficits explicit where relevant.

\emph{What applying the instrument revealed.} We applied the instrument to eight published human-referenced agent evaluations (\refcite{abhyankar2026}{Abhyankar et al., 2026}; \refcite{aggarwal2026}{Aggarwal et al., 2026}; \refcite{bonatti2024}{Bonatti et al., 2024}; \refcite{koh2024}{Koh et al., 2024}; \refcite{kwa2025}{Kwa et al., 2025}; \refcite{rawles2025}{Rawles et al., 2025}; \refcite{xie2024}{Xie et al., 2024}; \refcite{zhou2024}{Zhou et al., 2024}), coding each report against each field from its text. The coding used the instrument as it stood after a first round of five revisions made while completing it for our own cases. Of 120 report--field cells, 110 were applicable: 34 reported, 53 partly reported and 23 unavailable. On the five instrument-specific fields, 30 cells were applicable: 8 reported, 14 partly reported and 8 unavailable (73.3\% partly reported or unavailable), and no report stated a decision tolerance although every report interpreted the human--agent gap. The exercise prompted a second round of six revisions, such as asking whether human and agent results share a task support and a clock interval; the cells were not recoded under the revised version (Supplement S9). These codes describe what eight purposively chosen documents report, not errors in scientific practice or the prevalence of such gaps in the literature.

\subsection{Implications for HCI evaluation practice}\label{sec:7.3}

\textbf{Agent evaluators.} The evaluation question comes before the metric (stage 1): rapid assistance, unattended completion of lengthy tasks and operation under a limited interaction budget call for different criteria (an early deadline, terminal success, an action budget); these contexts are illustrations, not measured user requirements. Reporting the size of each deficit lets readers with other deadlines or tolerances draw their own conclusions, and one run per task describes those executions, not future interactions.

\textbf{Accessibility researchers.} Human interaction time in an accessibility benchmark describes performance under particular interfaces, assistive configurations and study conditions (\hyperref[sec:2.4]{Section 2.4}). A study that says agents are ``closer to'' or ``further from'' blind and low-vision users in efficiency must say whether it means scale or profile, because here the two moved Claude's margin in opposite directions. In planning a study, this means stating why a cohort is the relevant reference, documenting assistive technologies and settings, reporting unsuccessful and missing human attempts, and comparing plausible alternative constructions rather than choosing one silently (\hyperref[sec:4.3]{Section 4.3}). A human-referenced comparison is not an accessibility intervention: showing that an agent reduces burden for a population requires evaluation under that population's assistive conditions, with outcomes that matter to its members. Assistive-condition agent runs were not included in this analysis; the source benchmark reports lower agent success under assistive conditions (\refcite{gubbi2026b}{Gubbi Mohanbabu, Natalie, Kim, et al., 2026}), which a full accessibility comparison would need to address with its own references.

\textbf{Benchmark designers and maintainers.} The external cases show which records make secondary analyses interpretable (\hyperref[sec:6.6]{Section 6.6}). Maintainers can enable such analyses by recording task, environment, agent and harness versions; run identities and repetition structure; clock definitions and precision; outcome semantics, evaluator versions and corrections with their provenance; the handling of missing results; any human-reference construction; and cumulative success profiles or the aggregates needed to rebuild them. These need no participant-level data, but any release remains subject to consent, licensing and governance; exact weighted profiles can themselves disclose task-level information (\hyperref[fig:2]{Figure 2}).

\subsection{Limitations}\label{sec:7.4}

\emph{Scope and records.} The human-reference study uses one benchmark, two default agent configurations, one run per task and agent, and eight convenience participants per cohort, which constrains inference. Reference medians use valid successful sessions; goal-attainment times for unsuccessful or invalid attempts are unavailable, and recorded elapsed time ends at session termination. Different stopping rules, infrastructure and outcome assessment for people and agents can change what a recorded success or duration means (\hyperref[tab:1]{Table 1}). The source reports conflicting category-level success rates across sections, and the correct scope or version of some duration summaries remains unresolved (Supplement S7).

\emph{Labels and timing.} Independent review of the human and agent outcome labels has not been carried out, and success-label error (\refcite{dong2026}{Dong et al., 2026}) is distinct from clock error. Outcome labels matter most for the reference contrast: two success-to-failure relabellings can make the observed contrast non-negative (\hyperref[sec:5.2]{Section 5.2}). A hypothetical common reduction of about 44 s in every task's human reference duration would eliminate $\Delta$; whether such an offset is plausible is not established (Supplement S5).

\emph{Selection and cohort.} The task review was outcome-informed. Because every inclusion decision on the 12 tasks with differing instructions was enumerated, a blinded re-review that keeps the 43 tasks with identical instructions could not change the three-versus-one pattern or the sign of $\Delta$, although identical instructions do not guarantee identical environments; it could change the sign of $J_B(12)$. An AI desk audit of the published appendix identified possible instruction--end-state discrepancies and environment dependencies, without linking them to the frozen support or verifying actual outcomes. Excluding the blind and low-vision participant who used both a magnifier and a screen reader, as the source paper did for its interaction analysis, is an alternative cohort specification that we did not evaluate: the released records do not identify that participant without linkage we did not undertake, and Supplement S5 reports only fixed-support omissions of each participant.

\emph{Analysis status.} The full-profile and finite-horizon analyses were developed after the outcomes were known; the observed-reference profiles, their resampling and the crossed task and participant resampling were computed post hoc during revision, and the controlled replay was run by the authors, not independently. The participant resampling holds tasks and runs fixed, and the crossed resampling treats the selected support as a fixed sampling frame; neither represents a population of tasks or future runs. Generalising over tasks as well as participants would treat tasks as a random factor (\refcite{judd2012}{Judd et al., 2012}), which this fixed-task design does not attempt. The finite-horizon reversal depends on the horizon convention.

\emph{External cases and instrument.} The external cases are agent-only, use clocks or budgets that differ from Study I's and share one task frame; their harness, protocol chronology and evaluator corrections are reported by their sources rather than independently authenticated (Supplement S3.8--S3.9). The workflow and instrument are derived from these findings and were first checked on the three cases that are also their source. The audit of eight published evaluations is a document-based application by one AI-assisted coder, with every code tied to a quoted and machine-checked passage; it has no agreement statistic, and it is not an evaluation with practitioners: usability, adoption and effect on evaluation quality remain untested.

\section{Conclusion}\label{sec:8}

So whose efficiency counts? The appropriate human reference and completion criterion must follow from the evaluation objective rather than from the ranking they produce. On the observed records, a larger human-normalised margin concealed a smaller scale-independent advantage, and terminal success concealed earlier deficits. The observed reference-profile contrast was negative, but conditional resampling summaries included both signs. Retrospective deadlines changed the leader for every fixed weighting in a bounded family on every compatible task support, although the observed references disagreed only briefly.

The remedy is not a more complicated scalar score but a fuller account of what the score represents. Evaluators should justify whose recorded performance supplies the reference, specify when and how success is credited, distinguish session ends from goal attainment, and report the magnitude and duration of comparative differences together with the available evidence on uncertainty and repeat support. The practical change is also one of order: define the evaluation question, its completion criterion and any justified tolerance before inspecting comparative outcomes where possible. Reference construction and completion criteria are therefore not merely computational settings; they help define the question that the evaluation answers.

\section*{Methods note: use of AI tools}

\textbf{Declaration of Generative AI Use:} The authors conceived the study, formulated all mathematical definitions, directed every analytical step, and take full responsibility for the content of this manuscript. Under the authors' supervision, OpenAI ChatGPT was used for domain-specific literature search, background information gathering, and benchmark documentation checks, while Anthropic Claude (Claude Opus 5.5) was used to assist with Python analysis and verification code, figure specifications, and manuscript drafting and language refinement. All code, calculations, citations, and text were independently reviewed, audited, and verified by the authors against primary sources. The authors have checked the entire work and are responsible for all of it.

\section*{Ethics}

This study is a secondary computational analysis of publicly released benchmark session metadata and agent execution trajectories. It involved no recruitment, no interaction or intervention with any person, and no contact with the original participants. The human session records are released under CC BY 4.0 with participants identified only by study codes. We used task identifiers, success flags and timestamps only, accessed no screenshots, recordings, free text or demographic fields, attempted no re-identification or linkage, and publish only aggregates. Taking the definitions of the US Common Rule (45 CFR 46.102(e)(1) and (e)(5)) as a reference standard, the analysis obtains no information through intervention or interaction and uses no identifiable private information, so on our reading it does not meet the definition of research with human subjects. This is the authors' assessment, not a determination by an ethics committee or institution; none was sought. The source study reports that its procedure was approved by its university's institutional review board (\refcite{gubbi2026b}{Gubbi Mohanbabu, Natalie, Kim, et al., 2026}, \S{}3.1.3, arXiv version). The document-based audit in Supplement S9 used published papers only.

\section*{Data availability}

Human and agent session metadata: Reduced-A11y-CUA (\refcite{ucb2026b}{UC Berkeley HCI, 2026b}), pinned revision 26ee1103\allowbreak{}f74436cb\allowbreak{}7051543b\allowbreak{}a65d0c57\allowbreak{}902c0eb6, distributed under CC BY 4.0. All underlying session records derive from this public release. OSWorld-Verified trajectories: \refcite{xlangai_nd}{xlangai (n.d.)}, revision 5473c39e\allowbreak{}42a538a1\allowbreak{}87a9b2c2\allowbreak{}b499db59\allowbreak{}d560fd8c (MIT, as recorded in the archived source receipt). Repeated-run trajectories: mlfoundations/gelato-osworld-agent-trajectories, revision b9495a8e\allowbreak{}ca361b16\allowbreak{}d564e62c\allowbreak{}c0041ed3\allowbreak{}aecef618 (MIT per the dataset card at that revision), with the source authors' re-annotation report (\refcite{awadalla2025}{Awadalla et al., 2025}). No task-level rows, participant-level records or raw trajectories are redistributed. Aggregate results, verification code and figure sources will be deposited in a permanent public archive upon acceptance. For peer review, an aggregate-only bundle, authenticated by a separately supplied manifest hash, works at three levels: aggregate regeneration (it recomputes the reported aggregate arithmetic and redraws the figures from aggregate inputs); receipt checks (each post hoc value against its aggregate receipt, the audit summary against its coding table, with quotes and search log); and no source reconstruction, because participant-derived receipts need the participant-level metadata and an unreleased reviewed task ledger, so their analysis code and frozen protocols are included for reading only. It also contains the editable reporting instrument.